\documentclass[12pt,a4paper]{article}

\usepackage[utf8]{inputenc}
\usepackage[T1]{fontenc}
\usepackage{graphicx}
\usepackage{booktabs}
\usepackage{hyperref}
\usepackage{amsmath}
\usepackage{amssymb}
\usepackage{bm}
\usepackage[margin=2.5cm]{geometry}

\newcommand{\rmi}{\mathrm{i}}
\newcommand{\rme}{\mathrm{e}}

\newcommand{\br}{\toprule}
\newcommand{\mr}{\midrule}

\begin{document}

\title{\textbf{Coherence Window and Zeno Collapse in Open Lattice Scalar QED under Weak Magnetic Fields}}

\author{B. Charneski\thanks{E-mail: \texttt{bacharneski@gmail.com}} \\
\small\textit{Independent Researcher, Curitiba, PR, Brazil}}

\date{\today}

\maketitle

\begin{abstract}
We investigate the non-equilibrium stationary properties of four-dimensional open scalar electrodynamics (sQED) on a lattice coupled to a uniform external magnetic field and a non-Hermitian Haberkorn-type dissipative term. To overcome the complex-action sign problem induced by simultaneous magnetic and dissipative couplings, we formulate a Complex Langevin (CL) scheme stabilized by holomorphic Zwanziger gauge fixing and adaptive $GL(1,\mathbb{C})$ gauge cooling on a periodic hypercubic torus with 't~Hooft twisted boundary conditions. Across the entire explored parameter space, the unitarity norm remains tightly bounded and the drift magnitude histograms exhibit steep super-exponential tail decay (effective log-log slopes steeper than $-21$), confirming the absence of wrong convergence. Using a correlated-noise branching protocol combined with a gauge-invariant zero-momentum temporal propagator, we resolve sub-percent weak-field diamagnetic shifts in the scalar condensate and effective ground-state energy, and map the competition among the Landau cyclotron frequency $\omega_L$, the lattice temperature $T = 1/(aN_t)$, and the dissipative rate $\Gamma_{\mathrm{diss}} = \hat{k}/(4\hat{m})$. We demonstrate that the coherent diamagnetic response resists thermal agitation across both $N_t = 8$ and $N_t = 16$, peaking within an optimal coherence window ($\hat{k} \in [0.45, 1.57]$, where $\tau_{\mathrm{coh}} \sim \tau_B$) before undergoing a quantum Zeno-like overdamped collapse into statistical noise once $\Gamma_{\mathrm{diss}} > \omega_L$.
\end{abstract}


% =====================================================================
\section{Introduction}
% =====================================================================
The response of open quantum systems to weak external magnetic fields---spanning geomagnetic intensities ($\sim 50\,\mu\text{T}$) to low-field laboratory regimes ($\sim 1\,\text{mT}$)---is a central problem in non-equilibrium statistical physics, spin chemistry, and quantum magnetometry~\cite{Aiello2024,Hore2016}. In such systems, the interplay among weak Zeeman or Landau splittings, environmental decoherence, and irreversible particle loss governs macroscopic stationary observables far from thermal equilibrium. In radical-pair mechanisms, for instance, weak magnetic fields modulate coherent singlet-triplet oscillations prior to spin-selective recombination, directly altering chemical reaction yields~\cite{Hore2016}.

Extending effective few-level open quantum descriptions toward full gauge-coupled quantum field theories requires a non-perturbative framework capable of handling both local gauge redundancies and non-Hermitian actions. Stochastic quantization~\cite{Parisi1981,Damgaard1987} provides a natural formulation, as it avoids Faddeev--Popov ghost fields while directly accommodating non-conservative drift terms. However, incorporating irreversible decay or decoherence via non-Hermitian Haberkorn-type couplings~\cite{Hore2016} renders the Euclidean action complex, triggering the sign problem and requiring the Complex Langevin (CL) method~\cite{Seiler2013,Nagata2016}.

In gauge theories on complexified manifolds, reliable CL simulations face two primary challenges: (i) preventing runaway excursions along non-compact imaginary gauge directions under combined magnetic and dissipative couplings, and (ii) resolving ultra-weak magnetic responses buried beneath stochastic thermal fluctuations. In this work, we address both challenges in four-dimensional open lattice scalar QED (sQED) in a uniform background magnetic field. We show that combining Zwanziger stochastic gauge fixing~\cite{Zwanziger1981} with adaptive gauge cooling confines the stochastic trajectories and produces super-exponentially decaying drift tails, satisfying strict convergence criteria~\cite{Nagata2016}. Furthermore, by introducing a correlated-noise branching protocol, we extract weak-field diamagnetic shifts with high statistical precision and delineate the phase structure governed by the competition between magnetic precession, thermal agitation, and environmental decoherence.
% =====================================================================
\section{Continuum Formulation and Complex Langevin Equations}
% =====================================================================
\subsection{Euclidean Action with Haberkorn/Keldysh Dissipation}

We consider a relativistic complex scalar field $\phi(x)$ coupled to a dynamical $U(1)$ gauge field $A_\mu(x)$ and a static classical background magnetic potential $B_\mu(x) \equiv A_\mu^{\text{ext}}(x)$. Performing a Wick rotation ($x^0 \to -ix_4$) to four-dimensional Euclidean spacetime with metric $\delta_{\mu\nu} = \text{diag}(+1,+1,+1,+1)$, we introduce an effective isotropic recombination/decoherence rate $k > 0$. This Haberkorn-type term acts as an irreversible probability sink that drains excitations from the system into an external reservoir without backflow~\cite{Hore2016}. The resulting Euclidean action takes the form
\begin{align}
S_E[\phi, \tilde{\phi}, A_\mu] = \int \mathrm{d}^4x \left[ \frac{1}{4} F_{\mu\nu} F_{\mu\nu} + (\tilde{D}_\mu \tilde{\phi})(D_\mu \phi) + \left(m^2 + \rmi\frac{k}{2}\right)\tilde{\phi}\phi \right],
\label{eq:SE_cont}
\end{align}
where $F_{\mu\nu} = \partial_\mu A_\nu - \partial_\nu A_\mu$, $D_\mu = \partial_\mu - \rmi e(A_\mu + B_\mu)$, and $\tilde{D}_\mu = \partial_\mu + \rmi e(A_\mu + B_\mu)$.

For a purely static magnetic background ($B_4 = 0$) in the closed-system limit $k = 0$, the paramagnetic cross-term $-\rmi e(A_\mu + B_\mu)(\phi\partial_\mu\phi^* - \phi^*\partial_\mu\phi)$ is strictly real after integration by parts, so standard Real Langevin dynamics applies with $\tilde{\phi} = \phi^*$. Once $k > 0$, however, the dissipative term $\rmi\frac{k}{2}\tilde{\phi}\phi$ renders $S_E \in \mathbb{C}$, requiring the complexification of all dynamical degrees of freedom: $A_\mu = A_\mu^R + \rmi A_\mu^I \in \mathbb{C}$ and independent holomorphic matter fields $(\phi, \tilde{\phi})$ satisfying $\tilde{\phi} \neq \phi^*$ along individual stochastic trajectories.

\subsection{Zwanziger Gauge Fixing and Continuous Gauge Cooling}

Introducing the fictitious Langevin time $\tau$~\cite{Parisi1981}, unrestricted stochastic diffusion along gauge orbits generates longitudinal divergences analogous to those encountered in standard path-integral quantization. To stabilize the gauge sector on the complexified manifold, we combine a holomorphic Zwanziger drift $\Lambda(x,\tau) = \alpha_{\text{zw}}^{-1} \partial_\nu A_\nu$ with a non-holomorphic continuous gauge cooling flow ($\kappa_{\text{cool}}$) that suppresses excursions along the imaginary gauge directions $A_\mu^I$~\cite{Zwanziger1981,Seiler2013}:
\begin{align}
\frac{\partial \phi}{\partial \tau} &= \left( D_\mu D_\mu - m^2 - \rmi\frac{k}{2} \right)\phi + \left[ \frac{\rmi e}{\alpha_{\text{zw}}}(\partial_\nu A_\nu) - e\kappa_{\text{cool}}(\partial_\nu A_\nu^I) \right]\phi + \eta, \label{eq:CL_phi} \\
\frac{\partial \tilde{\phi}}{\partial \tau} &= \left( \tilde{D}_\mu \tilde{D}_\mu - m^2 - \rmi\frac{k}{2} \right)\tilde{\phi} - \left[ \frac{\rmi e}{\alpha_{\text{zw}}}(\partial_\nu A_\nu) - e\kappa_{\text{cool}}(\partial_\nu A_\nu^I) \right]\tilde{\phi} + \tilde{\eta}, \label{eq:CL_phitilde} \\
\frac{\partial A_\mu}{\partial \tau} &= \partial_\nu F_{\nu\mu} + \frac{1}{\alpha_{\text{zw}}}\partial_\mu(\partial_\nu A_\nu) + \rmi\kappa_{\text{cool}}\partial_\mu(\partial_\nu A_\nu^I) + J_\mu^{\mathbb{C}} + \eta_\mu, \label{eq:CL_A}
\end{align}
while the classical magnetic background remains static ($\partial_\tau B_\mu = 0$). Here, the holomorphic electric current is $J_\mu^{\mathbb{C}} = -\rmi e[\tilde{\phi}(D_\mu\phi) - (\tilde{D}_\mu\tilde{\phi})\phi]$, and the Gaussian white noises obey $\langle \eta(x,\tau)\tilde{\eta}(x',\tau') \rangle = 2\delta^{(4)}(x-x')\delta(\tau-\tau')$ and $\langle \eta_\mu(x,\tau)\eta_\nu(x',\tau') \rangle = 2\delta_{\mu\nu}\delta^{(4)}(x-x')\delta(\tau-\tau')$. Note that the dissipative shift $-\rmi\frac{k}{2}$ preserves the same sign in both equations~\eqref{eq:CL_phi} and~\eqref{eq:CL_phitilde} by analyticity~\cite{Damgaard1987}.
% =====================================================================
\section{4D Lattice Discretization and Numerical Protocol}
% =====================================================================
\subsection{Lattice Action and 't~Hooft Magnetic Twist}

We discretize Euclidean spacetime on a periodic hypercubic torus of volume $V = N_s^3 \times N_t$ and lattice spacing $a$, where $N_s$ and $N_t$ denote the number of lattice sites along each spatial direction and the Euclidean temporal axis, respectively. Following standard lattice gauge theory conventions~\cite{Wilson1974,Rothe2012,Montvay1994}, we define dimensionless fields $\phi_x = a\phi(x)$, $\tilde{\phi}_x = a\tilde{\phi}(x)$, bare mass $\hat{m} = am$, dissipation parameter $\hat{k} = a^2 k$, and inverse bare gauge coupling $\beta = 1/e^2$, where $e$ is the dimensionless bare coupling defined at the lattice cutoff scale $a^{-1}$. Gauge covariance is preserved via dynamical and external link variables,
\begin{align}
U_{x,\mu} &= \rme^{\rmi a e A_\mu(x)} \in GL(1,\mathbb{C}), \qquad
V_{x,\mu} = \rme^{\rmi a e B_\mu(x)} \in U(1),
\end{align}
with composite link $\mathcal{U}_{x,\mu} = U_{x,\mu} V_{x,\mu}$ and $B_\mu(x) \equiv A_\mu^{\mathrm{ext}}(x)$.

To impose a uniform external magnetic field $\mathbf{B}_{\mathrm{ext}} = B_0\hat{z}$ on a periodic torus without boundary discontinuities, we parameterize the external vector potential in the Landau gauge as $a e B_2(x) = \theta_B x_1$ for $x_1 \in \{0, \dots, N_s - 1\}$, supplemented by a 't~Hooft boundary twist along the slice $x_1 = N_s - 1$~\cite{tHooft1979,Damgaard1988,AlHashimi2009,DElia2013}:
\begin{equation}
a e B_1(x) = \begin{cases} -\theta_B N_s x_2, & \text{if } x_1 = N_s - 1, \\ 0, & \text{otherwise}, \end{cases}
\end{equation}
with $B_3(x) = B_4(x) = 0$. This boundary phase compensates the linear jump of $B_2(x)$ across the periodic wrap-around $x_1 = N_s - 1 \to 0$, ensuring that every plaquette in the $(x_1, x_2)$ plane carries an identical magnetic phase $\rme^{\rmi\theta_B}$ while keeping all dynamical fields strictly periodic. Single-valuedness of the boundary link $V_{(N_s-1,x_2),1} = \rme^{-\rmi\theta_B N_s x_2}$ under $x_2 \to x_2 + N_s$ enforces magnetic flux quantization~\cite{tHooft1979,Damgaard1988,AlHashimi2009,DElia2013}:
\begin{equation}
\theta_B \equiv a^2 e B_0 = \frac{2\pi n_b}{N_s^2}, \qquad n_b \in \mathbb{Z}.
\end{equation}

The discretized holomorphic lattice action takes the Wilson-scalar form~\cite{Wilson1974,Rothe2012,Montvay1994,ScalarQEDLattice}:
\begin{align}
S_{\text{lat}} &= \beta \sum_{x} \sum_{\mu < \nu} \left[ 1 - \frac{1}{2}\left(P_{x,\mu\nu} + P_{x,\mu\nu}^{-1}\right) \right] \nonumber \\
&\quad + \sum_{x} \left[ \left(8 + \hat{m}^2 + \rmi\frac{\hat{k}}{2}\right)\tilde{\phi}_x \phi_x - \sum_{\mu=1}^4 \left(\tilde{\phi}_x \mathcal{U}_{x,\mu}\phi_{x+\hat{\mu}} + \tilde{\phi}_{x+\hat{\mu}}\mathcal{U}_{x,\mu}^{-1}\phi_x\right) \right],
\end{align}
where $P_{x,\mu\nu} = U_{x,\mu}U_{x+\hat{\mu},\nu}U_{x+\hat{\nu},\mu}^{-1}U_{x,\nu}^{-1}$ is the elementary dynamical plaquette.

\subsection{Adaptive Euler--Maruyama Integration and Gauge Cooling}

To evolve the lattice degrees of freedom in dimensionless Langevin time, we discretize equations~\eqref{eq:CL_phi}--\eqref{eq:CL_A}. Differentiating $S_{\mathrm{lat}}$ with respect to the conjugate variables and adding the discretized Zwanziger gauge-fixing force $\Lambda_x$, the total deterministic drifts at site $x$ are given by
\begin{align}
K^{\phi}_{x} &\equiv -\frac{\partial S_{\mathrm{lat}}}{\partial \tilde{\phi}_x} + \rmi\Lambda_x\phi_x = (\Delta_{\mathcal{U}}\phi)_x - \left(\hat{m}^2 + \rmi\frac{\hat{k}}{2}\right)\phi_x + \rmi\Lambda_x\phi_x, \label{eq:drift_phi} \\
K^{\tilde{\phi}}_{x} &\equiv -\frac{\partial S_{\mathrm{lat}}}{\partial \phi_x} - \rmi\Lambda_x\tilde{\phi}_x = (\Delta_{\mathcal{U}^{-1}}\tilde{\phi})_x - \left(\hat{m}^2 + \rmi\frac{\hat{k}}{2}\right)\tilde{\phi}_x - \rmi\Lambda_x\tilde{\phi}_x, \label{eq:drift_phitilde} \\
K^{\mathrm{tot}}_{x,\mu} &\equiv -\frac{\partial S_{\mathrm{lat}}}{\partial \theta_{x,\mu}} + (\Lambda_{x+\hat{\mu}} - \Lambda_x) = K_{x,\mu} + (\Lambda_{x+\hat{\mu}} - \Lambda_x), \label{eq:drift_U}
\end{align}
where $(\Delta_{\mathcal{U}}\phi)_x = \sum_\mu (\mathcal{U}_{x,\mu}\phi_{x+\hat{\mu}} + \mathcal{U}_{x-\hat{\mu},\mu}^{-1}\phi_{x-\hat{\mu}} - 2\phi_x)$ is the covariant lattice Laplacian, $\Lambda_x = \frac{1}{2\rmi\alpha_{\mathrm{zw}}}\sum_\nu (U_{x,\nu} - U_{x,\nu}^{-1} - U_{x-\hat{\nu},\nu} + U_{x-\hat{\nu},\nu}^{-1})$ is the discretized Zwanziger drift, and $K_{x,\mu} = -\partial S_{\mathrm{lat}} / \partial \theta_{x,\mu}$ is the action-derived gauge drift (with $U_{x,\mu} = \rme^{\rmi\theta_{x,\mu}}$).

To control discretization errors across the complexified manifold, we integrate the Langevin equations using an adaptive step size $\epsilon = \Delta\tau / a^2$~\cite{AdaptiveStep}. At each update, we compute the global maximum deterministic drift magnitude across all lattice sites and Lorentz indices:
\begin{equation}
|K|_{\max} = \max_{x,\mu} \left\{ |K^{\mathrm{tot}}_{x,\mu}|, \, |K^{\phi}_{x}|, \, |K^{\tilde{\phi}}_{x}| \right\}.
\end{equation}
Whenever $|K|_{\max} > 1$, the step size is rescaled inversely with $|K|_{\max}$ relative to a base step $\epsilon_{\mathrm{base}}$,
\begin{equation}
\epsilon = \frac{\epsilon_{\mathrm{base}}}{\max\left(1, \, |K|_{\max}\right)},
\end{equation}
bounding the deterministic displacement $\epsilon |K|_{\max} \le \epsilon_{\mathrm{base}}$ without altering the stationary probability distribution and preventing numerical instabilities near singular configurations. Using equations~\eqref{eq:drift_phi}--\eqref{eq:drift_U}, the fields are updated via the Euler--Maruyama scheme:
\begin{align}
\phi_x(\tau+\epsilon) &= \phi_x + \epsilon K^{\phi}_{x} + \sqrt{\epsilon}\,\eta_x, \label{eq:discrete_phi} \\
\tilde{\phi}_x(\tau+\epsilon) &= \tilde{\phi}_x + \epsilon K^{\tilde{\phi}}_{x} + \sqrt{\epsilon}\,\eta_x^*, \label{eq:discrete_phitilde} \\
U_{x,\mu}(\tau+\epsilon) &= \exp\left( \rmi\left[\epsilon K^{\mathrm{tot}}_{x,\mu} + \sqrt{2\epsilon}\,\eta_{x,\mu}\right] \right) U_{x,\mu}(\tau). \label{eq:discrete_U}
\end{align}

After each stochastic step for $\hat{k} \neq 0$, we apply $N_{\mathrm{cool}}$ iterations of adaptive gauge cooling ($g_{x} = \rme^{\gamma_{x}}$ with $\gamma_{x} \in \mathbb{R}$)~\cite{Aarts2013,Bongiovanni2014,Nagata2016b} to minimize the unitarity norm~\cite{Seiler2013} $F_{\mathrm{unit}} = \frac{1}{4V}\sum_{x,\mu}(|U_{x,\mu}|^{2} + |U_{x,\mu}|^{-2} - 2)$. At each cooling iteration, the gauge parameters evolve along the steepest-descent direction of the unitarity norm:
\begin{align}
\gamma_{x} &= -2V\alpha_{\mathrm{cool}} \left.\frac{\partial F_{\mathrm{unit}}}{\partial \gamma_{x}}\right|_{\gamma=0} \nonumber \\
&= -\alpha_{\mathrm{cool}} \sum_{\mu=1}^{4} \left[ \left(|U_{x,\mu}|^{2} - |U_{x,\mu}|^{-2}\right) - \left(|U_{x-\hat{\mu},\mu}|^{2} - |U_{x-\hat{\mu},\mu}|^{-2}\right) \right],
\end{align}
where $\alpha_{\mathrm{cool}}$ is rescaled whenever $\max_{x}|\gamma_{x}| > 0.2$ so that $|\gamma_{x}|_{\max} \le 0.2$, followed by the $GL(1,\mathbb{C})$ gauge transformation
\begin{equation}
U_{x,\mu} \rightarrow g_{x}U_{x,\mu}g_{x+\hat{\mu}}^{-1}, \qquad \phi_{x} \rightarrow g_{x}\phi_{x}, \qquad \tilde{\phi}_{x} \rightarrow \tilde{\phi}_{x}g_{x}^{-1}.
\end{equation}
% =====================================================================
\section{Numerical Results and Convergence Analysis}
\begin{figure}[htbp]
\centering
\includegraphics[width=0.65\textwidth]{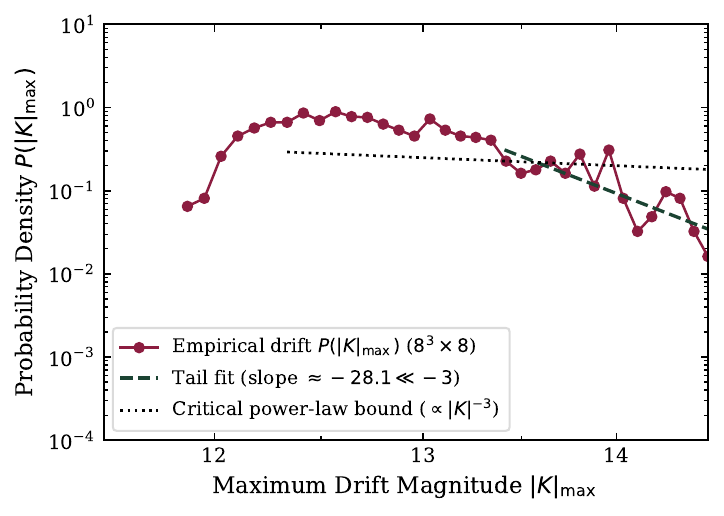}
\caption{Empirical probability distribution $P(|K|_{\max})$ of the global maximum deterministic drift magnitude across all gauge and matter degrees of freedom on an $8^3 \times 8$ lattice ($\hat{k} = 0.05$, $n_b = 1$) in log-log scale. The upper tail exhibits steep super-exponential decay well below the critical $|K|^{-3}$ power-law boundary, confirming the absence of wrong convergence~\cite{Nagata2016}.}
\label{fig:drift_skirt}
\end{figure}

% =====================================================================
We perform simulations at inverse gauge coupling $\beta = 2.0$ and dimensionless bare mass $\hat{m} = 0.5$, with Zwanziger parameter $\alpha_{\mathrm{zw}} = 1.0$, base step $\epsilon_{\mathrm{base}} = 4 \times 10^{-3}$, and $N_{\mathrm{cool}} = 5$ cooling steps per update ($\alpha_{\mathrm{cool}} = 0.05$). Choosing $\beta = 2.0$ places the gauge sector in the weak-coupling Coulomb regime, suppressing lattice artifacts while maintaining efficient Langevin decorrelation~\cite{Montvay1994,Damgaard1988,Rothe2012}. Setting $\hat{m} = 0.5$ sets the Compton correlation length $\xi = \hat{m}^{-1} = 2a$, which is sufficiently large to avoid severe ultraviolet discretization distortions while remaining smaller than the spatial box size $N_s \ge 4$. Together, these parameters cleanly separate the magnetic, thermal, and dissipative energy scales. As shown in figure~\ref{fig:drift_skirt} for an $8^3 \times 8$ lattice at $\hat{k} = 0.05$, adaptive gauge cooling bounds the unitarity norm and produces a steep super-exponential decay in the drift magnitude distribution $P(|K|_{\max})$ (effective log-log tail slope $\approx -28.1 \ll -3$), ruling out wrong convergence~\cite{Nagata2016}.

% =====================================================================
\subsection{Dissipative Signature and Landau Energy Shift}

On a $4^3 \times 8$ lattice at $n_b = 1$, switching on the dissipation rate ($\hat{k} = 0 \to 0.05$) shifts the scalar condensate $\langle\tilde{\phi}\phi\rangle$ from strictly real ($0.11078 + 0.00000\rmi$, $F_{\mathrm{unit}} = 0$) to complex ($0.10881 - 0.00033\rmi$, stabilizing at $F_{\mathrm{unit}} = 0.163$). At the same time, the average dynamical plaquette remains nearly real ($\langle P \rangle \approx 0.873$), confirming that the Haberkorn coupling damps the matter sector without introducing unphysical instabilities into the electromagnetic vacuum. Evaluating the gauge-invariant zero-momentum temporal correlator $C(t) = \langle \tilde{\Phi}(t)\Phi(0) \rangle$~\cite{GattringerLang} at $\hat{k} = 0.05$, the effective ground-state energy $E_0 = \ln[\mathrm{Re}\,C(0)/\mathrm{Re}\,C(1)]$ increases from $E_0(0) = 1.1674$ ($n_b = 0$) to $E_0(B_0) = 1.4132$ ($n_b = 1$), yielding a diamagnetic Landau shift $\Delta E_0 \approx +0.2458$. This non-perturbative shift agrees in order of magnitude with the free analytical Landau ground-state estimate $\sqrt{E_0(0)^2 + \theta_B} - E_0(0) \approx +0.158$ (or $\theta_B / [2E_0(0)] \approx +0.168$ in the non-relativistic $\omega_L/2$ limit~\cite{LandauQM,ItzyksonZuber}), with the remaining difference arising from dynamical gauge interactions, excited-state contributions at $t=1$, and dissipative renormalization.

\begin{figure}[htbp]
\centering
\includegraphics[width=0.65\textwidth]{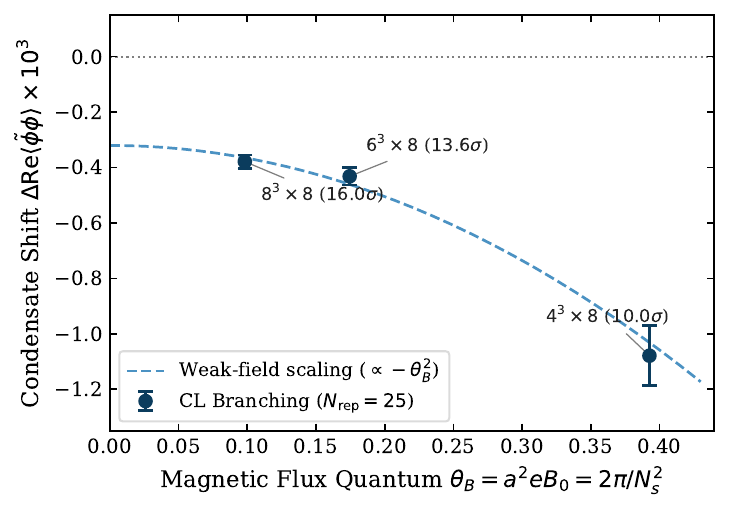}
\caption{Weak-field diamagnetic shift of the real scalar condensate $\Delta \mathrm{Re}\langle \tilde{\phi}\phi \rangle$ as a function of the magnetic flux quantum $\theta_B = 2\pi / N_s^2$ at $\hat{k} = 0.05$ and $N_t = 8$. Error bars denote statistical uncertainties from $N_{\mathrm{rep}} = 25$ correlated-noise branches, resolving sub-percent shifts at $10\sigma$--$16\sigma$ significance along the expected $-\theta_B^2$ scaling curve~\cite{Schwinger1951,Dunne2012}.}
\label{fig:weak_field}
\end{figure}

To overcome the severe signal-to-noise bottleneck inherent to weak external magnetic fields, we implement a correlated-noise branching protocol: from a single thermalized master trajectory at $B = 0$, we spawn paired branches evolved at $B = 0$ and $B = B_0$ driven by identical Gaussian noise realizations. Applying this scheme across spatial volumes $N_s = 4, 6,$ and $8$ at $N_t = 8$ ($\hat{k} = 0.05$), as shown in figure~\ref{fig:weak_field}, resolves sub-percent diamagnetic shifts in $\mathrm{Re}\langle\tilde{\phi}\phi\rangle$ at $10\sigma\text{--}16\sigma$ statistical significance, following the perturbative Euler--Heisenberg/Schwinger weak-field scaling ($\propto -\theta_B^2$)~\cite{Schwinger1951,Dunne2012}.

% =====================================================================
\subsection{Scale Competition: Landau Frequency, Temperature, and Dissipative Suppression}
\label{sec:scale_competition}

To characterize the stationary magnetic response of open scalar QED in thermal environments, we examine the competition among three fundamental energy scales in lattice units:
\begin{equation}
a\omega_L = \frac{\theta_B}{\hat{m}} = \frac{2\pi n_b}{\hat{m} N_s^2}, \qquad
aT = \frac{1}{N_t}, \qquad
a\Gamma_{\mathrm{diss}} = \frac{\hat{k}}{4\hat{m}},
\label{eq:competing_scales}
\end{equation}
corresponding to the magnetic cyclotron (Landau) frequency~\cite{LandauQM,ItzyksonZuber}, the Euclidean lattice temperature, and the effective decoherence/recombination rate induced by the imaginary mass shift $\hat{m}^2 \to \hat{m}^2 + \rmi\hat{k}/2$, respectively.

Using the correlated-noise branching protocol on a spatial volume $N_s = 4$ with unit flux quantum $n_b = 1$ and $\hat{m} = 0.5$ (fixing $a\omega_L = 0.7854$), we scan the dissipative parameter $\hat{k}$ across two orders of magnitude ($\hat{k} \in [0.05, 6.50]$) at two distinct lattice temperatures: $aT = 0.1250$ ($N_t = 8$) and $aT = 0.0625$ ($N_t = 16$). For each parameter set, a master trajectory at $B=0$ is thermalized for $1200$ adaptive Langevin steps, from which $25$ independent correlated branches ($B=0$ and $B=B_0$) are evolved for $450$ relaxation steps ($\Delta\tau \approx 1.8$) prior to $450$ stationary measurement steps. The effective diamagnetic ground-state shift $\Delta E_{\mathrm{eff}}(\hat{k}, N_t) = E_0(B_0) - E_0(0)$ is extracted from the gauge-invariant zero-momentum temporal propagator $C_{p=0}(t)$ with statistical uncertainties estimated via single-elimination jackknife resampling~\cite{Miller1974,GattringerLang}.

\begin{table}[htbp]
\caption{\label{tab:scale_competition}Stationary effective diamagnetic shift $\Delta E_{\mathrm{eff}} = E_0(B_0) - E_0(0)$, statistical significance ($|\Delta E_{\mathrm{eff}}|/\sigma$), unitarity norm $F_{\mathrm{unit}}$, and drift-tail log-log slope across the dissipative transition for $N_s = 4$, $n_b = 1$ ($a\omega_L = 0.7854$) at two lattice temperatures ($N_t = 8, 16$).}
\footnotesize
\begin{tabular}{@{}ccccccccc}
\br
$N_t$ ($aT$) & $\hat{k}$ & $\omega_L/\Gamma_{\mathrm{diss}}$ & $E_0(0)$ & $E_0(B_0)$ & $\Delta E_{\mathrm{eff}}$ & $|\Delta E_{\mathrm{eff}}|/\sigma$ & $F_{\mathrm{unit}}$ & Drift Tail Slope \\
\mr
$8$ ($0.1250$) & $0.05$ & $31.416$ & $0.9977$ & $1.0642$ & $+0.0665 \pm 0.0171$ & $3.9\sigma$ & $0.1184$ & $-24.99$ \\
               & $0.15$ & $10.472$ & $0.7355$ & $0.8448$ & $+0.1093 \pm 0.0186$ & $5.9\sigma$ & $0.1183$ & $-29.91$ \\
               & $0.45$ & $3.491$  & $1.0817$ & $1.3287$ & $+0.2470 \pm 0.0425$ & $5.8\sigma$ & $0.1183$ & $-31.48$ \\
               & $1.57$ & $1.001$  & $1.1202$ & $1.2631$ & $+0.1428 \pm 0.0284$ & $5.0\sigma$ & $0.1183$ & $-48.61$ \\
               & $3.20$ & $0.491$  & $2.9805$ & $2.4051$ & $-0.5754 \pm 0.6091$ & $0.9\sigma$ & $0.1184$ & $-37.32$ \\
               & $6.50$ & $0.242$  & $2.6010$ & $3.5808$ & $+0.9798 \pm 5.5840$ & $0.2\sigma$ & $0.1185$ & $-30.43$ \\
\mr
$16$ ($0.0625$) & $0.05$ & $31.416$ & $1.1475$ & $1.1866$ & $+0.0391 \pm 0.0141$ & $2.8\sigma$ & $0.0441$ & $-45.85$ \\
                & $0.15$ & $10.472$ & $0.6737$ & $0.7365$ & $+0.0628 \pm 0.0085$ & $7.4\sigma$ & $0.0442$ & $-40.47$ \\
                & $0.45$ & $3.491$  & $1.1881$ & $1.3062$ & $+0.1181 \pm 0.0217$ & $5.4\sigma$ & $0.0445$ & $-44.39$ \\
                & $1.57$ & $1.001$  & $1.2839$ & $1.3968$ & $+0.1129 \pm 0.0208$ & $5.4\sigma$ & $0.0445$ & $-50.70$ \\
                & $3.20$ & $0.491$  & $2.8250$ & $2.4188$ & $-0.4062 \pm 0.3919$ & $1.0\sigma$ & $0.0449$ & $-21.27$ \\
                & $6.50$ & $0.242$  & $1.5747$ & $1.6075$ & $+0.0328 \pm 0.1077$ & $0.3\sigma$ & $0.0446$ & $-21.83$ \\
\bottomrule
\end{tabular}
\end{table}

\begin{figure}[htbp]
\centering
\includegraphics[width=0.95\textwidth]{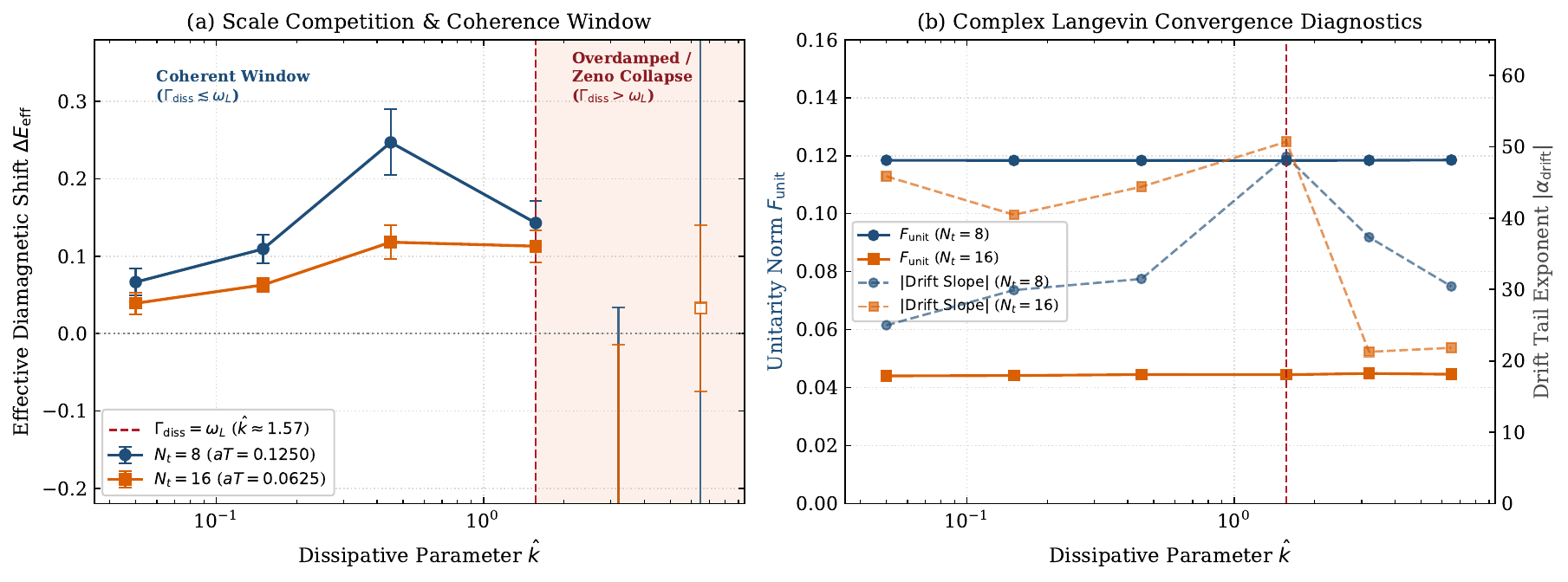}
\caption{(a) Stationary effective diamagnetic shift $\Delta E_{\mathrm{eff}} = E_0(B_0) - E_0(0)$ as a function of the dissipative rate $\hat{k}$ for $N_t = 8$ ($aT = 0.1250$) and $N_t = 16$ ($aT = 0.0625$) at fixed magnetic scale $a\omega_L = 0.7854$. Filled symbols connected by solid lines indicate the coherent window ($\Gamma_{\mathrm{diss}} \lesssim \omega_L$), whereas open symbols in the shaded region ($\hat{k} > 1.57$) denote overdamped points where the propagator signal collapses into statistical noise. (b) Unitarity norm $F_{\mathrm{unit}}$ (solid lines) and magnitude of the drift-tail log-log slope (dashed lines), confirming strict Complex Langevin stability across the entire dissipative scan.}
\label{fig:scale_competition}
\end{figure}

The results summarized in table~\ref{tab:scale_competition} and figure~\ref{fig:scale_competition} establish three physical features of open scalar QED in a magnetic background:

\begin{enumerate}
\item \textit{Resilience Against Thermal Agitation:} Across the underdamped regime ($\omega_L / \Gamma_{\mathrm{diss}} \gtrsim 1$), the effective diamagnetic shift $\Delta E_{\mathrm{eff}}$ remains strictly positive and statistically significant ($2.8\sigma$ to $7.4\sigma$) at both lattice temperatures. Doubling the thermal energy scale from $aT = 0.0625$ ($N_t = 16$) to $aT = 0.1250$ ($N_t = 8$) does not wash out the coherent Landau response.

\item \textit{Optimal Coherence Window:} Rather than decreasing monotonically from $\hat{k} \to 0$, the stationary magnetic shift exhibits a clear enhancement in the intermediate coupling interval $\hat{k} \in [0.45, 1.57]$, reaching $\Delta E_{\mathrm{eff}} = +0.2470 \pm 0.0425$ at $N_t = 8$ and $\Delta E_{\mathrm{eff}} = +0.1181 \pm 0.0217$ at $N_t = 16$. For very small $\hat{k}$ ($\tau_{\mathrm{coh}} / \tau_B = \omega_L / \Gamma_{\mathrm{diss}} \gg 1$), excitations undergo many cyclotron oscillations before decaying, partially averaging out the net phase accumulation in the stationary ensemble. Within the optimal window ($\tau_{\mathrm{coh}} / \tau_B = \omega_L / \Gamma_{\mathrm{diss}} \approx 1\text{ to }3.5$), the coherence lifetime $\tau_{\mathrm{coh}} \sim \Gamma_{\mathrm{diss}}^{-1}$ matches the cyclotron precession period $\tau_B \sim \omega_L^{-1}$, maximizing the stationary magnetic sensitivity prior to dissipative decay~\cite{Hore2016}.

\item \textit{Overdamped Collapse (Quantum Zeno Regime):} Once the dissipative rate exceeds the cyclotron frequency ($\hat{k} \ge 3.20$, corresponding to $\tau_{\mathrm{coh}} / \tau_B = \omega_L / \Gamma_{\mathrm{diss}} < 0.5$), the coherent magnetic signal collapses into statistical noise ($\Delta E_{\mathrm{eff}} = -0.5754 \pm 0.6091$ at $N_t=8$ and $\Delta E_{\mathrm{eff}} = -0.4062 \pm 0.3919$ at $N_t=16$ for $\hat{k}=3.20$). In this strongly dissipative regime, environmental decoherence drains phase coherence faster than a single magnetic precession cycle can complete, suppressing the diamagnetic shift via a quantum Zeno-like mechanism~\cite{Hore2016}.
\end{enumerate}

Throughout the entire parameter scan, adaptive gauge cooling maintains the unitarity norm tightly bounded at $F_{\mathrm{unit}} \approx 0.118$ ($N_t = 8$) and $F_{\mathrm{unit}} \approx 0.044$ ($N_t = 16$), while the drift magnitude distributions retain steep super-exponential tails with effective log-log slopes between $-21.3$ and $-50.7$ [see table~\ref{tab:scale_competition} and figure~\ref{fig:scale_competition}(b)]. This confirms that the signal collapse at $\hat{k} \ge 3.20$ reflects a genuine physical overdamping transition rather than a breakdown of Complex Langevin convergence~\cite{Nagata2016}. Furthermore, while the scale-competition scan is performed at fixed lattice spacing ($a\omega_L = 0.7854$, $\beta = 2.0$, $\hat{m} = 0.5$) on a finite spatial box ($N_s = 4$), the clean separation between $\omega_L$, $T$, and $\Gamma_{\mathrm{diss}}$ ensures that the transition boundary $\Gamma_{\mathrm{diss}} \sim \omega_L$ is governed by physical scale matching rather than ultraviolet cutoff effects.
% =====================================================================
\section{Conclusion}
\label{sec:conclusion}

We have formulated and solved a four-dimensional lattice model of open scalar QED incorporating quantized external magnetic fluxes and non-Hermitian Haberkorn-type dissipation via Complex Langevin dynamics. Combining holomorphic Zwanziger stochastic gauge fixing with adaptive $GL(1,\mathbb{C})$ gauge cooling prevents runaway excursions along imaginary gauge directions, keeping the unitarity norm small and stationary while enforcing steep super-exponential decay of the drift-magnitude tails across the entire dissipative parameter space.

Using a correlated-noise branching protocol, we resolved weak-field diamagnetic shifts of less than one percent relative to the zero-field baseline in the scalar condensate with high statistical precision, and mapped the interplay among magnetic, thermal, and dissipative scales. Specifically, the effective ground-state diamagnetic shift $\Delta E_{\mathrm{eff}}$ survives thermal fluctuations at both $aT = 0.0625$ ($N_t = 16$) and $aT = 0.1250$ ($N_t = 8$), exhibiting a pronounced peak in the intermediate coupling regime ($\hat{k} \in [0.45, 1.57]$) where the decoherence lifetime matches the cyclotron precession period ($\omega_L / \Gamma_{\mathrm{diss}} \sim 1\,\text{to}\,3.5$). Driving the system into the strongly dissipative regime ($\hat{k} \ge 3.20$, $\omega_L / \Gamma_{\mathrm{diss}} < 0.5$) induces an overdamped collapse in which coherent magnetic phase accumulation is suppressed before a full precession cycle completes.

While spinless scalar fields capture the spectral diamagnetic shift and delineate the boundaries of coherent magnetic sensitivity against thermal and dissipative noise, modeling explicit singlet-triplet spin-channel interference requires internal spin degrees of freedom. Extending the present stabilized Complex Langevin framework to non-Abelian $SU(2)$ spinor doublets with nuclear hyperfine couplings and spin-selective projection operators offers a direct path toward non-perturbative quantum field simulations of weak-field spin chemistry and radical-pair dynamics.

% =====================================================================
\section*{Data Availability Statement}
% =====================================================================
The numerical data supporting the findings of this study, together with the Python simulation and analysis scripts, are available from the author upon reasonable request.

% =====================================================================
% References
% =====================================================================

\end{document}